\documentclass[aps,prd,reprint,superscriptaddress,amsmath,amssymb,nofootinbib,floatfix,nolongbibliography]{revtex4-2}
\usepackage{graphicx,booktabs,bm}
\usepackage[hidelinks]{hyperref}
\hypersetup{
  pdftitle={Improving neutrino mass constraints with a compressed marked bispectrum},
  pdfauthor={Jian Qin, Sheng Zheng, Hao-Ran Yu, and Yangyang Li}}
\newcommand{\mn}{M_\nu}
\newcommand{\pmk}{P_O}
\newcommand{\ku}{h\,\mathrm{Mpc}^{-1}}
\newcommand{\ru}{h^{-1}\,\mathrm{Mpc}}
\newcommand{\mev}{\mathrm{meV}}
\newcommand{\av}[1]{\langle #1\rangle_V}
\newcommand{\tr}{^{\mathsf T}}

\newcommand{\massBase}{15.05}
\newcommand{\massJoint}{5.56}
\newcommand{\massGain}{63.04}
\newcommand{\massLow}{61.73}
\newcommand{\massHigh}{64.35}
\newcommand{\Bamp}{0.500}
\newcommand{\Jamp}{0.026}
\newcommand{\gainT}{50.57}
\newcommand{\gainF}{38.69}
\newcommand{\rhoPMin}{0.331}
\newcommand{\rhoPMax}{0.500}
\newcommand{\rhoQMin}{0.020}
\newcommand{\rhoQMax}{0.026}

\newcommand{\tTail}{37.5}
\newcommand{\fTail}{62.7}

\newcommand{\vectorSigma}{5.565}
\newcommand{\mainSigma}{5.563}
\newcommand{\coldGain}{0.58}
\newcommand{\coldLow}{-0.63}
\newcommand{\coldHigh}{1.79}
\newcommand{\smoothGain}{63.17}
\newcommand{\smoothP}{0.499}
\newcommand{\smoothQ}{0.024}
\newcommand{\modelMass}{5.73}
\newcommand{\diluteRho}{0.235}
\newcommand{\compRho}{0.006}
\newcommand{\predMass}{5.575}
\newcommand{\refMass}{5.577}
\newcommand{\fixedBase}{13.03}
\newcommand{\fixedJoint}{5.56}
\newcommand{\finiteSmooth}{5.98}
\newcommand{\finiteTotal}{7.52}
\newcommand{\crossZero}{0.2420}
\newcommand{\crossT}{0.3675}
\newcommand{\crossF}{0.4898}
\newcommand{\TFdiff}{-0.050}
\newcommand{\TFlow}{-0.160}
\newcommand{\TFhigh}{0.060}
\newcommand{\halfCovLow}{62.34}
\newcommand{\halfCovHigh}{63.70}
\newcommand{\halfCovMax}{2.17}
\newcommand{\halfDerLow}{62.92}
\newcommand{\halfDerHigh}{63.15}
\newcommand{\halfDerMax}{0.37}
\newcommand{\singleRows}{
0.50 & O & 16.67 & 9.63 & 0.524 & 0.217 \\
0.50 & T & 23.60 & 10.16 & 0.633 & 0.200 \\
0.50 & F & 41.28 & 11.31 & 0.543 & 0.119 \\
\midrule
0.80 & O & 15.05 & 5.56 & 0.500 & 0.026 \\
0.80 & T & 7.93 & 3.92 & 0.436 & 0.020 \\
0.80 & F & 6.31 & 3.87 & 0.331 & 0.026 \\
}
\begin{document}
\title{Improving neutrino mass constraints with a compressed marked bispectrum}
\author{Jian Qin}
\email[Contact author: ]{qinjian@ctgu.edu.cn}
\affiliation{College of Mathematics and Physics, China Three Gorges University, Yichang
443002, People's Republic of China}
\affiliation{Center for Astronomy and Space Sciences, China Three Gorges
University, Yichang 443002, People's Republic of China}
\affiliation{Shanghai Key Laboratory of Particle Physics and Cosmology, Shanghai, 200240, China}
\author{Sheng Zheng}
\email[Contact author: ]{zhengsheng@ctgu.edu.cn}
\affiliation{College of Mathematics and Physics, China Three Gorges University, Yichang
443002, People's Republic of China}
\affiliation{Center for Astronomy and Space Sciences, China Three Gorges
University, Yichang 443002, People's Republic of China}
\author{\mbox{Hao-Ran}~Yu}
\email[Contact author: ]{haoran@xmu.edu.cn}
\affiliation{Department of Astronomy, Xiamen University, Xiamen 361005, China}
\author{Yangyang Li}
\affiliation{College of Mathematics and Physics, China Three Gorges University, Yichang
443002, People's Republic of China}
\affiliation{Center for Astronomy and Space Sciences, China Three Gorges
University, Yichang 443002, People's Republic of China}

\begin{abstract}
Massive neutrinos affect how small-scale clustering varies between overdense and underdense regions.
The bispectrum of a marked matter field probes this dependence through the correlation between long-wavelength fluctuations and local small-scale power.
Using the Quijote simulations at $z=0$, we show that adding the marked bispectrum to the power spectrum of the same field substantially tightens constraints on the sum of the neutrino masses $\mn$.
We compress the bispectrum into a weighted sum of ten cubic moments of three filtered maps.
For our reference mark at $k_{\max}=0.80\,\ku$, adding this statistic to the marked power spectrum reduces the marginalized error on $\mn$ by a factor of $2.71$, from $\massBase$ to $\massJoint\,\mev$ per $(1\,h^{-1}\,\mathrm{Gpc})^3$ box in a six-parameter Fisher forecast.
The correlation with the fluctuation amplitude $\sigma_8$ falls from $\Bamp$ to $\Jamp$.
To understand the origin of this gain, we compare different matter fields in the same simulation snapshots.
For our reference mark, the gain nearly vanishes when we use only cold dark matter and baryons, but is restored when we include neutrinos as a uniform background.
These results suggest that the gain arises primarily from the dilution of the cold matter density contrast by weakly clustering neutrinos.
We recover nearly the same gain when we calibrate the bispectrum compression weights using the response to dilution in simulations with massless neutrinos.
\end{abstract}
\maketitle
\raggedbottom

\section{Introduction}
Neutrino oscillations set a lower limit of about $0.06\,\mathrm{eV}$ on the sum of the neutrino masses $\mn$ for normal ordering~\cite{NuFit,NuReview}.
Cosmological upper limits approach this value, but depend on the expansion history~\cite{NuModel,NuDE,NuBackground}.
In flat $\Lambda$CDM, baryon acoustic oscillation measurements from DESI DR2 combined with cosmic microwave background data give $\mn<0.064\,\mathrm{eV}$ at $95\%$ confidence~\cite{DESIDRtwo,DESINu}.
Allowing the dark energy equation of state to vary as $w(a)=w_0+w_a(1-a)$ relaxes the limit to $0.16\,\mathrm{eV}$~\cite{DESIDRtwo}.

The growth of structure offers a complementary probe of $\mn$.
Free streaming slows the growth of matter fluctuations on scales where neutrinos cluster weakly~\cite{NuGrowth,NuReview}.
At a single redshift, a lower fluctuation amplitude $\sigma_8$ can mimic part of this suppression in the power spectrum.
Neutrinos also affect how small-scale power varies with the density of the surrounding region~\cite{ChiangNu,KamalBS,KamalKernel}.
The squeezed bispectrum measures this response to a long-wavelength perturbation~\cite{LocalPower}.
In simulated halo and galaxy catalogs, the bispectrum helps distinguish the effects of $\mn$ from those of other parameters~\cite{HahnHalo,HahnGalaxy,Yankelevich}.

\begin{figure*}[!t]
\centering
\includegraphics[width=\textwidth]{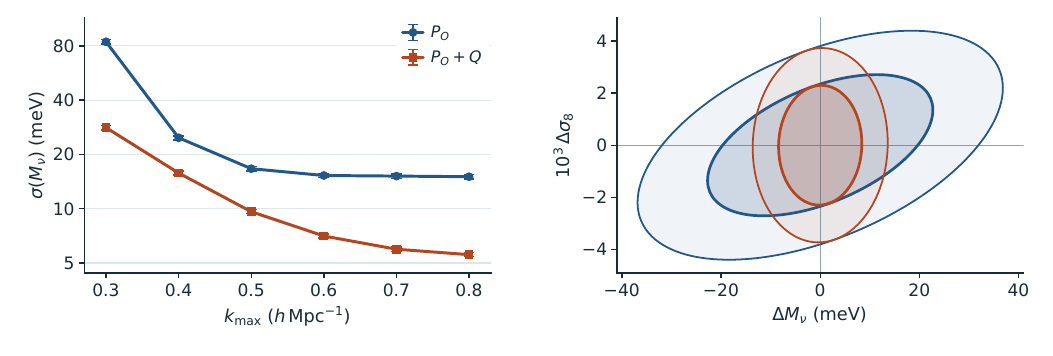}
\caption{Marginalized Fisher constraints for mark $O$ from the power spectrum $\pmk$ alone (blue) and with the compressed bispectrum $Q$ (red). In the left panel we vary the common cutoff $k_{\max}$ and recalibrate $Q$ at each step. Bars give pointwise $95\%$ jackknife intervals. The right panel shows the marginalized $68\%$ and $95\%$ contours in the $\mn$--$\sigma_8$ plane at $k_{\max}=0.80\,\ku$. We impose no prior on $\mn$. Table~\ref{tab:one} summarizes the results for marks $T$ and $F$.}
\label{fig:constraints}
\end{figure*}

The marked power spectrum also probes the dependence of clustering on environment.
Each point receives a weight, or mark, set by the surrounding density.
Such weights have been used to test modified gravity~\cite{White,Valogiannis,ZhangMG,Aviles}.
Neutrinos cluster less strongly than cold matter and therefore account for a larger fraction of the mass in underdense regions.
Massara \textit{et al.}~\cite{Massara} showed that giving these regions more weight tightens forecasts for $\mn$ from the matter power spectrum.
They later extended the analysis to mock galaxy catalogs~\cite{MassaraGalaxy}.

In sparse samples, this weighting also amplifies shot noise~\cite{Marinucci,SimBIG}.
Marked statistics have yielded constraints on $\sigma_8$ from galaxies in the Baryon Oscillation Spectroscopic Survey~\cite{SimBIG} and on $S_8=\sigma_8(\Omega_m/0.3)^{1/2}$ from Hyper Suprime-Cam weak lensing maps~\cite{HSC}.
Simulations have explored their use in 21-cm maps during and after reionization~\cite{Kamran,EoR,SKAhi,SKA,SKAcross}.

Because the mark depends on density, the marked power spectrum already contains weighted integrals of the matter bispectrum and higher-order correlations~\cite{PhilcoxMark,PhilcoxRSD,EbinaWhite,Marinucci,Ebina}.
Recent studies have optimized the density weights~\cite{Cowell,MarkEFT,MarkNN} or defined marks using the geometry of the cosmic web~\cite{Webs,Morph}.
Other work has compared marking with alternative nonlinear transformations~\cite{Wavelets,Peron,Zhou} and tested Gaussian likelihoods for these statistics~\cite{Park}.

Even after marking, $\mn$ and $\sigma_8$ can have similar effects on the power spectrum~\cite{Krishnaraj}.
A change in the initial amplitude affects how structure grows. Neutrinos also contribute to the mean matter density on scales where they cluster weakly~\cite{Bayer}.
In an underdense region, for example, this smooth component partially fills the deficit in cold matter.
The two effects can produce similar power spectra while leaving different correlations among Fourier modes.

Jung \textit{et al.}~\cite{Jung} used a modal expansion of the marked halo bispectrum to constrain primordial non-Gaussianity.
Here we show that the marked matter bispectrum can help distinguish the effects of $\mn$ and $\sigma_8$ and improve constraints on $\mn$ beyond those from the marked power spectrum alone.

To compress the bispectrum, we split the marked matter field into three Fourier bands.
Following Komatsu, Spergel, and Wandelt~\cite{KSW}, we evaluate sums over Fourier triangles by averaging products of the resulting maps in real space~\cite{SmithZaldarriaga,Schmittfull,Byun,Hou}.
We combine these cubic moments into a single statistic $Q$.
In the Quijote simulations we isolate the effect of dilution by replacing the neutrino density with its spatial mean while keeping the cold matter distribution fixed.
We use this picture to predict the weights of $Q$ from simulations with massless neutrinos.

\section{The compressed bispectrum}
Let $\delta$ denote the total matter density contrast and $\delta_R$ its average within a sphere of radius $R$.
Following Massara \textit{et al.}~\cite{Massara}, we define the mark and the marked density contrast as
\begin{align}
 m(\bm x)&=\left[\frac{1+\delta_s}{1+\delta_s+\delta_R(\bm x)}\right]^p, \label{eq:mark}\\
 \delta_O(\bm x)&=\frac{[1+\delta(\bm x)]m(\bm x)}
 {\av{(1+\delta)m}}-1,\label{eq:contrast}
\end{align}
where $\av{\cdot}$ denotes a volume average.
We analyze three marks, all with $\delta_s=0.25$.
Our reference mark $O$ has $R=10\,\ru$ and $p=2$.
We denote its power spectrum by $\pmk$.
For comparison, we also consider $T$ ($R=7.5\,\ru$, $p=2.5$) and $F$ ($R=5\,\ru$, $p=2$).

\begin{table}[!t]
\caption{Marginalized mass errors and correlations for each mark ($k_{\max}$ in $\ku$). For $F$ at $k_{\max}=0.50$, $X_3=0$, leaving four cubic moments.}
\label{tab:one}
\centering
\setlength{\tabcolsep}{3pt}
\begin{tabular*}{\columnwidth}{@{\extracolsep{\fill}}ccrrrr@{}}
\toprule
& & \multicolumn{2}{c}{$\sigma_\nu$ (meV)} & \multicolumn{2}{c}{$\rho(\mn,\sigma_8)$}\\
\cmidrule(lr){3-4}\cmidrule(lr){5-6}
$k_{\max}$ & Mark & $P$ & $P+Q$ & $P$ & $P+Q$\\
\midrule
\singleRows
\bottomrule
\end{tabular*}
\end{table}

For $O$, the linear approximation gives~\cite{PhilcoxMark}
\begin{equation}
 \delta_O(\bm k)\simeq [1-1.6\,W_{\rm TH}(kR)]\,\delta(\bm k),
 \label{eq:linear}
\end{equation}
where $W_{\rm TH}$ is the normalized spherical top-hat window.
The factor in brackets tends to $-0.6$ at small $k$ and to unity at large $k$.
In the simulations, the cross-correlation coefficient between the marked and total matter fields changes from negative to positive at $k=\crossZero$, $\crossT$, and $\crossF\,\ku$ for $O$, $T$, and $F$, respectively.

This sign change motivates our choice of three Fourier bands covering $0<k\leq k_{\max}$.
The middle band brackets the zero crossing. In units of $\ku$, it spans $(0.20,0.25]$ for $O$, $(0.30,0.40]$ for $T$, and $(0.30,0.50]$ for $F$.
Transforming the bands back to real space gives the maps $X_1$, $X_2$, and $X_3$ in order of increasing $k$.
With the transition isolated in $X_2$, we can weight the cubic terms involving this map separately.

\begin{figure*}[!t]
\centering
\includegraphics[width=\textwidth]{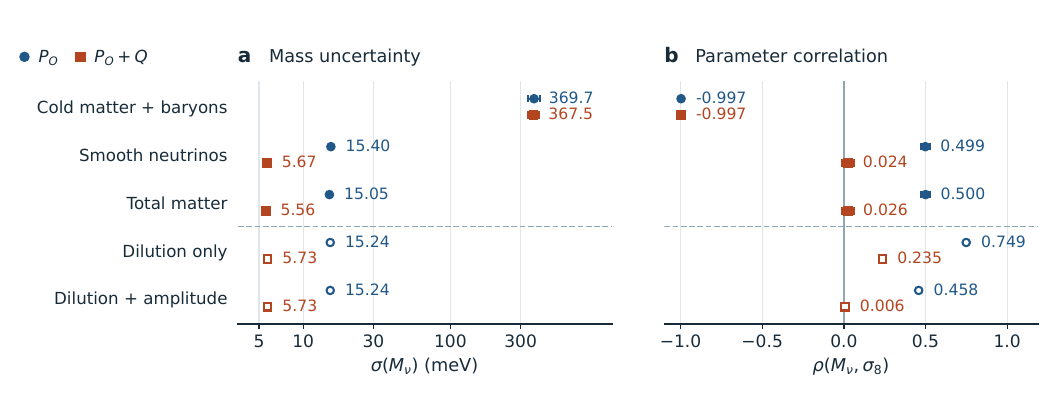}
\caption{Marginalized mass error (a) and mass--amplitude correlation (b) for mark $O$ at $k_{\max}=0.80\,\ku$. Above the dashed line we change the density field used to measure both statistics in the same snapshots. Bars give pointwise $95\%$ jackknife intervals. Below the line we replace only the mass derivative in the forecast, first with the response to dilution and then including the change in the cold matter amplitude at fixed total matter $\sigma_8$. All rows use the same weights for $Q$.}
\label{fig:dilution}
\end{figure*}

Our compressed bispectrum is the volume average of a cubic polynomial evaluated at each grid point,
\begin{equation}
 Q=\left\langle \sum_{1\leq i\leq j\leq k\leq 3}
 w_{ijk}X_i X_j X_k\right\rangle_V .
 \label{eq:q}
\end{equation}
The moment $\av{X_3^3}$ measures the asymmetry of fluctuations in the highest band.
The moments $\av{X_1X_3^2}$ and $\av{X_2X_3^2}$ measure how the local power $X_3^2$ varies with the longer-wavelength fields.
We evaluate the polynomial in one pass over the grid.

For each mark, we derive the weights $w_{ijk}$ from a joint Fisher analysis of the power spectrum and cubic moments.
For $O$, the data vector $\bm y$ contains the bins of $\pmk$ and the ten moments $\av{X_iX_jX_k}$.
Let $C$ be its covariance and $J$ the matrix of derivatives of its mean.
At fixed $C$, the Fisher matrix is $J\tr C^{-1}J$.

To first order, we require $\bm a\tr\bm y$ to have unit response to $\mn$ and zero response to the other five parameters.
This gives $J\tr\bm a=\bm e_\nu$, where $\bm e_\nu$ selects $\mn$.
The minimum-variance solution is~\cite{Heavens,Alsing}
\begin{equation}
 \bm a=C^{-1}J(J\tr C^{-1}J)^{-1}\bm e_\nu.
 \label{eq:weights}
\end{equation}
We take the last ten entries of $\bm a$ as the weights $w_{ijk}$ and rescale them so that $\max|w_{ijk}|=1$.
Since we keep every power bin, we can recover $\bm a\tr\bm y$ from $\pmk$ and $Q$.
For the same $C$ and $J$, compressing the ten moments therefore preserves the marginalized Fisher constraint on $\mn$.

\section{Simulations and forecasts}
We use the real-space total matter field at $z=0$ in periodic Quijote boxes of side $1000\,\ru$~\cite{Quijote}.
We assign the density to a $512^3$ grid with a piecewise cubic spline and retain the assignment window.
After marking, we impose the same $k_{\max}$ on the power spectrum and all three triangle sides.
We bin the power spectrum in units of the fundamental wavenumber $2\pi/L_{\rm box}$ and truncate the final bin at the cutoff.

We vary six parameters without priors.
Their fiducial values are $\Omega_m=0.3175$, $\Omega_b=0.049$, $h=0.6711$, $n_s=0.9624$, $\sigma_8=0.834$, and $\mn=0$.
In each of 16 matched sets of simulations, we use centered differences for the first five parameters, with steps $(0.01,0.002,0.02,0.02,0.015)$.
For $\mn$ we fit a cubic through the measurements at $0$, $0.1$, $0.2$, and $0.4\,\mathrm{eV}$ and take its slope at zero~\cite{HahnHalo}.
These four runs use Zel'dovich initial conditions and the same linear total matter $\sigma_8$~\cite{Quijote,MoonNorm}.

For $T$ and $F$, we test 21 pairs of band edges at $k_{\max}=0.80\,\ku$ on 512 fiducial boxes and eight matched sets from the calibration sample.
For each of these marks we keep the pair that gives the smallest mass error.
With the edges fixed, we determine the weights in Eq.~\eqref{eq:weights} for each mark and cutoff using all 1536 calibration boxes and the mean derivatives from the eight sets.

We apply these weights to all 3072 boxes and 16 matched sets, including the calibration runs.
Let $J_s$ denote the derivative matrix from set $s$ and $\widehat\Psi$ the inverse sample covariance with the dimension-dependent Hartlap correction~\cite{Hartlap}.
To avoid correlating derivative noise with itself~\cite{Coulton,WilsonNoise}, we pair distinct sets in the Fisher matrix,
\begin{equation}
 F=\frac{1}{N_{\rm der}(N_{\rm der}-1)}
 \sum_{s\ne t} J_s\tr\widehat\Psi J_t ,
 \label{eq:fisher}
\end{equation}
where $N_{\rm der}$ counts the matched sets.
The marginalized mass error is $\sigma_\nu=\sqrt{(F^{-1})_{\nu\nu}}$.
We jackknife the boxes and the matched sets separately. For each comparison we omit the same realization from both forecasts.
The paired intervals quantify sampling uncertainty at fixed bands and weights. They exclude uncertainty from band selection and weight calibration.

\section{Results}
\subsection{Neutrino mass constraints}

For our reference mark $O$, adding $Q$ to the 127 bins of $\pmk$ at $k_{\max}=0.80\,\ku$ reduces $\sigma_\nu$ from $\massBase$ to $\massJoint\,\mev$ per box (Fig.~\ref{fig:constraints}, left).
The fractional reduction $\mathcal G=1-\sigma_\nu(P+Q)/\sigma_\nu(P)$ is $\massGain\%$, with a paired $95\%$ jackknife interval of $[\massLow,\massHigh]\%$.
The marginalized correlation between $\mn$ and $\sigma_8$ falls from $\Bamp$ to $\Jamp$ (Fig.~\ref{fig:constraints}, right).

At the same cutoff, combining $\pmk$ with $Q$ or with all ten cubic moments gives nearly identical mass errors of $\mainSigma$ and $\vectorSigma\,\mev$, respectively.

Changing the mark has a larger effect (Table~\ref{tab:one}).
At $k_{\max}=0.50\,\ku$, $O$ gives the tightest constraint both with and without $Q$.
For $T$ and $F$, extending the power spectrum alone from $0.60$ to $0.80\,\ku$ reduces $\sigma_\nu$ by $\tTail\%$ and $\fTail\%$, respectively.
Adding $Q$ at $0.80\,\ku$ further reduces $\sigma_\nu$ by $\gainT\%$ for $T$ and $\gainF\%$ for $F$.
At this cutoff, $O$ gives the largest fractional gain, but $T$ and $F$ yield smaller joint errors because their power spectra alone constrain $\mn$ more tightly.
The difference $\sigma_\nu(F)-\sigma_\nu(T)$ is $\TFdiff\,\mev$, with a paired $95\%$ interval of $[\TFlow,\TFhigh]\,\mev$ that includes zero.

For all three marks, adding $Q$ weakens the $\mn$--$\sigma_8$ degeneracy at both cutoffs in Table~\ref{tab:one}.
At $0.80\,\ku$, $\rho(\mn,\sigma_8)$ ranges from $\rhoPMin$ to $\rhoPMax$ for $P$ alone and from $\rhoQMin$ to $\rhoQMax$ for $P+Q$.

\subsection{Origin of the neutrino mass sensitivity}

Let $f_\nu=\Omega_\nu/\Omega_m$ be the neutrino mass fraction. The total matter density contrast is
\begin{equation}
 \delta_m=(1-f_\nu)\delta_{cb}+f_\nu\delta_\nu ,
 \label{eq:mixture}
\end{equation}
where $\delta_{cb}$ and $\delta_\nu$ are the density contrasts of cold dark matter plus baryons and of neutrinos, respectively.
For perfectly smooth neutrinos, $\delta_\nu=0$ and the contrast is reduced by a factor $1-f_\nu$.

We isolate dilution in Fig.~\ref{fig:dilution} using mark $O$.
For each massive-neutrino snapshot, we keep the evolved $\delta_{cb}$ fixed and apply the mark separately to $\delta_{cb}$, $(1-f_\nu)\delta_{cb}$, and $\delta_m$.
For $\delta_{cb}$, adding $Q$ reduces the mass error by $\coldGain\%$ (paired $95\%$ interval $[\coldLow,\coldHigh]\%$).
Including a uniform neutrino background brings the reduction to $\smoothGain\%$, close to $\massGain\%$ for the full field.
With smooth neutrinos, the correlation between $\mn$ and $\sigma_8$ falls from $\smoothP$ to $\smoothQ$.

In the smooth limit, keeping the linear total matter $\sigma_8$ fixed requires $\sigma_{8,cb}\simeq\sigma_8/(1-f_\nu)$.
If we neglect changes in the shape of the linear spectrum and in the growth kernels, the $n$th-order contribution to the total density scales as
\begin{equation}
 \delta_m^{(n)}\propto (1-f_\nu)\sigma_{8,cb}^n
 \simeq (1-f_\nu)^{1-n}\sigma_8^n .
 \label{eq:growth}
\end{equation}
For $\delta_{cb}$, the linear power spectrum and tree-level bispectrum scale as $\sigma_{8,cb}^2$ and $\sigma_{8,cb}^4$, respectively.
Both therefore constrain the same combination $\sigma_8/(1-f_\nu)$, leaving $\mn$ and $\sigma_8$ degenerate in this approximation.
For total matter, dilution cancels in the linear power spectrum but leaves a factor $(1-f_\nu)^{-1}$ in the tree-level bispectrum through the second-order density perturbation.
To test whether this difference survives nonlinear evolution and marking, we model the response of both statistics.

We rescale the density contrast as $\delta\to(1-f)\delta$ before marking.
Writing $D_f$ for the derivative at $f=0$, we obtain for the mean data vector
\begin{equation}
 \frac{\partial\bar{\bm y}}{\partial\mn}\simeq
 \frac{df_\nu}{d\mn}\left(D_f\bar{\bm y}
 +\sigma_8\frac{\partial\bar{\bm y}}{\partial\sigma_8}\right).
 \label{eq:dilution}
\end{equation}
We evaluate $D_f\bar{\bm y}$ in 16 additional massless boxes, differentiating the mark and the normalization in Eq.~\eqref{eq:contrast}.
We use $df_\nu/d\mn=0.0751\,\mathrm{eV}^{-1}$ from the simulation particle masses.
Dilution alone predicts a joint error of $\modelMass\,\mev$ [Fig.~\ref{fig:dilution}(a)].
The second term shifts the mass derivative along the $\sigma_8$ direction. With $\sigma_8$ free, this leaves the mass error unchanged but shifts the predicted correlation from $\diluteRho$ to $\compRho$ [Fig.~\ref{fig:dilution}(b)].

Finally, we use $D_f\bar{\bm y}$ in place of the mass derivative to determine the weights in Eq.~\eqref{eq:weights}.
Equation~\eqref{eq:weights} projects out the $\sigma_8$ term.
With the same bands, we test both sets of weights on the 1536 boxes and eight matched sets excluded from calibration, using the simulated mass derivatives.
The mass errors are $\predMass\,\mev$ with the new weights and $\refMass\,\mev$ with the original weights.
For $T$ and $F$, the two sets of weights yield gains that differ by less than 0.02 percentage points on the same held-out sample.
In the full sample, replacing the neutrino density with its spatial mean changes the gain by less than 0.4 percentage points for either mark.
These results suggest that the sensitivity of $Q$ to $\mn$ arises primarily from the dilution of the cold matter density contrast by neutrinos.

\begin{figure*}[!t]
\centering
\includegraphics[width=\textwidth]{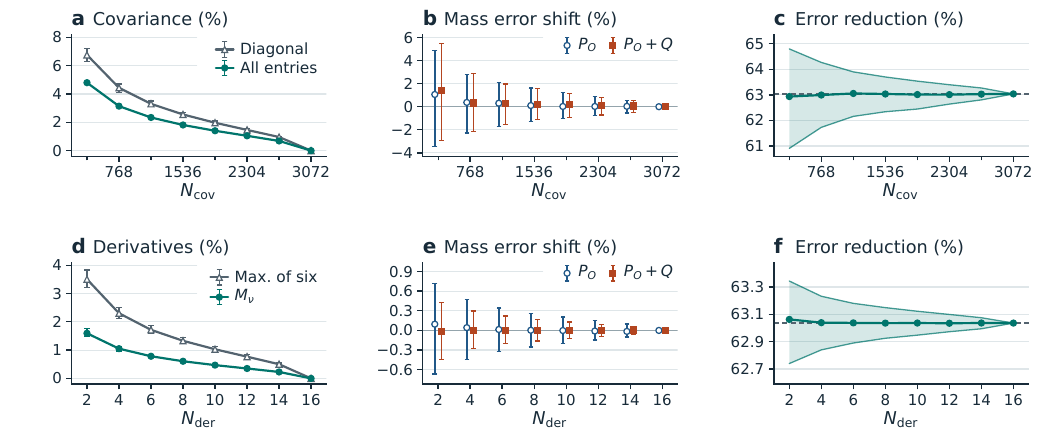}
\caption{Convergence at $k_{\max}=0.80\,\ku$ as we vary the number of fiducial boxes (top) or matched sets (bottom). The left panels show changes in the covariance or derivatives of $\pmk+Q$, the middle panels the fractional shift in $\sigma_\nu$, and the right panels the reduction $\mathcal G$ in the mass error. Points mark medians across subsets. Bars and shading give central $68\%$ ranges.}
\label{fig:convergence}
\end{figure*}

\section{Discussion}
The marked power spectrum and bispectrum respond differently to dilution by neutrinos.
This helps break the $\mn$--$\sigma_8$ degeneracy.

For mark $O$ at $k_{\max}=0.80\,\ku$, adding $Q$ reduces $\sigma_\nu$ from $\fixedBase$ to $\fixedJoint\,\mev$ even with $\sigma_8$ fixed.
The smooth and full fields give similar marginalized errors near $\mn=0$.
Using the slope over $0$--$0.4\,\mathrm{eV}$ instead gives $\finiteSmooth$ and $\finiteTotal\,\mev$, respectively.
For our main forecast, halving the number of fiducial boxes or matched sets at fixed weights shifts the median joint error by less than $0.2\%$ (Fig.~\ref{fig:convergence}).

Our forecast assumes a three-dimensional map of total matter~\cite{Bayer}.
Weak lensing probes a projection of this field.
Galaxy surveys require modeling bias, shot noise, peculiar velocities and survey geometry~\cite{MassaraGalaxy,Marinucci,Ebina}.

\begin{acknowledgments}
We thank the National Natural Science Foundation of China for its support through grants 12673010, 12603012, and U2031202.
We thank the Quijote collaboration for making its simulations publicly available.
\end{acknowledgments}

\section*{Data availability}
The simulations are available through the \href{https://quijote-simulations.readthedocs.io/en/latest/access.html}{Quijote public archive}~\cite{Quijote}.
The accompanying analysis package contains the simulation identifiers, power spectra and cubic moments for each box, the weights, and the code to reproduce the forecasts and figures.

\appendix*
\section{Convergence with sample size}
\label{app:convergence}
Following Massara \textit{et al.}~\cite{MassaraGalaxy}, we vary the number of fiducial boxes $N_{\rm cov}$ and matched sets $N_{\rm der}$ one at a time with the weights fixed (Fig.~\ref{fig:convergence}).
We draw 1024 subsets without replacement for each $N_{\rm cov}<3072$ and use all subsets for each $N_{\rm der}$ shown.
At full sample size the spread vanishes by construction.

We measure changes relative to the full sample.
After dividing each observable by its full-sample standard deviation, we compute the rms change in covariance entries.
For each derivative vector $\bm j$, we report $\|\Delta\bm j\|/\|\bm j\|$, using the full covariance to define $\|\bm v\|^2=\bm v\tr C^{-1}\bm v$.
Panel (d) shows the change for $\mn$ and the largest change among the six derivatives.

The central $68\%$ range of $\mathcal G$ is $[\halfCovLow,\halfCovHigh]\%$ for 1536 boxes and $[\halfDerLow,\halfDerHigh]\%$ for eight matched sets.
In each subset we find the largest absolute fractional shift among the six parameter errors from $\pmk+Q$.
The medians across subsets are $\halfCovMax\%$ and $\halfDerMax\%$, respectively.

\raggedright
\end{document}